\PassOptionsToPackage{unicode}{hyperref}
\PassOptionsToPackage{hyphens}{url}
\documentclass[
  english,
]{article}
\usepackage{xcolor}
\usepackage[margin=1in]{geometry}
\usepackage{amsmath,amssymb}
\usepackage{iftex}
\ifPDFTeX
  \usepackage[T1]{fontenc}
  \usepackage[utf8]{inputenc}
  \usepackage{textcomp} 
\else 
  \usepackage{unicode-math} 
  \defaultfontfeatures{Scale=MatchLowercase}
  \defaultfontfeatures[\rmfamily]{Ligatures=TeX,Scale=1}
\fi
\usepackage{lmodern}
\ifPDFTeX\else
\fi
\IfFileExists{upquote.sty}{\usepackage{upquote}}{}
\IfFileExists{microtype.sty}{
  \usepackage[]{microtype}
  \UseMicrotypeSet[protrusion]{basicmath} 
}{}
\makeatletter
\@ifundefined{KOMAClassName}{
  \IfFileExists{parskip.sty}{%
    \usepackage{parskip}
  }{
    \setlength{\parindent}{0pt}
    \setlength{\parskip}{6pt plus 2pt minus 1pt}}
}{
  \KOMAoptions{parskip=half}}
\makeatother
\usepackage{graphicx}
\makeatletter
\newsavebox\pandoc@box
\newcommand*\pandocbounded[1]{
  \sbox\pandoc@box{#1}%
  \Gscale@div\@tempa{\textheight}{\dimexpr\ht\pandoc@box+\dp\pandoc@box\relax}%
  \Gscale@div\@tempb{\linewidth}{\wd\pandoc@box}%
  \ifdim\@tempb\p@<\@tempa\p@\let\@tempa\@tempb\fi
  \ifdim\@tempa\p@<\p@\scalebox{\@tempa}{\usebox\pandoc@box}%
  \else\usebox{\pandoc@box}%
  \fi%
}
\def\fps@figure{htbp}
\makeatother
\NewDocumentCommand\citeproctext{}{}

\makeatletter
 \let\@cite@ofmt\@firstofone
 \def\@biblabel#1{}
 \def\@cite#1#2{{#1\if@tempswa , #2\fi}}
\makeatother
\newlength{\cslhangindent}
\newlength{\csllabelwidth}
\newenvironment{CSLReferences}[2] 
 {\begin{list}{}{%
  \setlength{\itemindent}{0pt}
  \setlength{\leftmargin}{0pt}
  \setlength{\parsep}{0pt}
  \ifodd #1
   \setlength{\leftmargin}{\cslhangindent}
   \setlength{\itemindent}{-1\cslhangindent}
  \fi
  \setlength{\itemsep}{#2\baselineskip}}}
 {\end{list}}
\usepackage{calc}

\ifLuaTeX
\usepackage[bidi=basic,shorthands=off]{babel}
\else
\usepackage[bidi=default,shorthands=off]{babel}
\fi
\ifLuaTeX
  \usepackage{selnolig} 
\fi
\providecommand{\tightlist}{%
  \setlength{\itemsep}{0pt}\setlength{\parskip}{0pt}}
\usepackage{amsthm}
\usepackage{booktabs}
\usepackage{etoolbox}
\AtBeginEnvironment{CSLReferences}{\setlength{\parskip}{0pt}}
\let\OldCSLReferences\CSLReferences
\let\OldendCSLReferences\endCSLReferences
\renewenvironment{CSLReferences}[2]{\OldCSLReferences{#1}{0}}{\OldendCSLReferences}
\newtheorem{theorem}{Theorem}
\newtheorem{proposition}[theorem]{Proposition}
\newtheorem{corollary}[theorem]{Corollary}
\theoremstyle{definition}
\newtheorem{definition}[theorem]{Definition}
\newtheorem{remark}[theorem]{Remark}

\usepackage{bookmark}
\IfFileExists{xurl.sty}{\usepackage{xurl}}{} 
\makeatletter
\@ifundefined{xmpquote}{}{}
\makeatother
\hypersetup{
  pdftitle={Hyperbolic-Type Transformations: Superpositions of Exponential Functions},
  pdflang={en},
  hidelinks,
  pdfcreator={LaTeX via pandoc}}

\title{Hyperbolic-Type Transformations: Superpositions of Exponential
Functions}
\author{Esben H{\o}g\\
Department of Mathematical Sciences, Aalborg University\\
\texttt{esben@math.aau.dk}}
\date{December 15, 2026}

\begin{document}
\maketitle
\begin{abstract}
The hyperbolic sine is an equal-weight, \(\frac{1}{2}\) and
\(\frac{1}{2}\), superposition of the exponential functions
\(\mathrm{e}^{x}\) and \(-\mathrm{e}^{-x}\). We study the family
obtained by letting the weights be free,
\(x\mapsto\alpha\mathrm{e}^{x}-\beta\mathrm{e}^{-x}\) with
\(\alpha,\beta>0\), and its inverse, a transformation of the whole real
line that behaves like the logarithm in both tails. The family is the
orbit of \(\sinh\) under translations of the argument and scalings of
the value, and its inverse interpolates between the logarithm
(\(\beta\to0\)) and the identity (\(\beta\to\infty\)), with explicit
error bounds. The construction extends to superpositions with different
rates, \(\alpha\mathrm{e}^{px}-\beta\mathrm{e}^{-qx}\). When the
transformed variable is Gaussian, the original variable has a Johnson
\(S_U\) distribution with location zero, and the probability of a
non-positive value is \(\Phi(\gamma)\), where \(\gamma\) is Johnson's
asymmetry parameter. Only the product \(\alpha\beta\) is identified in a
model with a free location, so that \(\alpha=1\) is a normalization
without loss of generality. For the resulting one-parameter family we
derive the profile likelihood and its score, equivariance properties of
the maximum likelihood estimator, and the limits of the profile
likelihood, which nest the normal and log-normal models; the likelihood
is unbounded when the sample contains exact zeros. For dependent data,
least squares estimation of the transformation parameter is degenerate
and must be replaced by a Jacobian-normalized criterion. The results are
illustrated on day-ahead electricity prices, which are frequently zero
or negative.


\end{abstract}

\section{Introduction}\label{introduction}

A logarithmic transformation is the standard device when the variability
of a positive quantity is proportional to its level. It is undefined at
zero and for negative values, and there are by now many series of
interest that are not strictly positive: electricity prices are the
leading example, with day-ahead prices in several European bidding zones
being zero or negative on a substantial fraction of days (Schneider
2011; H{\o}g 2026). Net flows, profits, balances and interest rates are
others.

The inverse hyperbolic sine,
\(\sinh^{-1}(y)=\log\bigl(y+\sqrt{y^{2}+1}\bigr)\), is defined on the
whole real line, is approximately linear near the origin and
approximately logarithmic in both tails. It was introduced as a
transformation to normality by Johnson (1949), proposed as an
alternative to the power transformations of Box and Cox (1964) by
Burbidge et al. (1988), and is widely used in applied econometrics,
where its dependence on the unit of measurement of \(y\) has been
pointed out repeatedly (Bellemare and Wichman 2020; Norton 2022; Mullahy
and Norton 2024). Other transformations that accommodate non-positive
values include the modulus transformation of John and Draper (1980), the
family of Yeo and Johnson (2000) and the hyperbolic power
transformations of Tsai et al. (2017); see also Bickel and Doksum (1981)
and the sinh-arcsinh distributions of Jones and Pewsey (2009).

This paper approaches the inverse hyperbolic sine from a different
angle. The function
\(\sinh(x)=\tfrac12\mathrm{e}^{x}-\tfrac12\mathrm{e}^{-x}\) is a
superposition of two exponential functions, one governing the behaviour
for large positive arguments and one governing it for large negative
arguments. We let the two weights be free and study \[
\sinh_{(\alpha,\beta)}(x)=\alpha\,\mathrm{e}^{x}-\beta\,\mathrm{e}^{-x},\qquad \alpha,\beta>0,
\] together with its inverse \(\sinh^{-1}_{(\alpha,\beta)}\). Writing
\(z=\mathrm{e}^{x}\), the relation is \(y=\alpha z-\beta/z\): for
\(\beta=0\) the transformation is the logarithm, and the term
\(-\beta/z\) is what admits non-positive values of \(y\). We build on
the hyperbolic sine rather than the hyperbolic cosine because only the
former is a bijection.

The contributions are as follows.

\begin{enumerate}
\def\labelenumi{\arabic{enumi}.}
\tightlist
\item
  \emph{Structure.} The family \(\{\sinh_{(\alpha,\beta)}\}\) is exactly
  the orbit of \(\sinh\) under translations of the argument and positive
  scalings of the value (Proposition \ref{prop:canonical}). Translation,
  scaling and reflection identities follow (Corollary
  \ref{cor:identities}), and they are what drives the statistical
  results.
\item
  \emph{Interpolation.} The inverse interpolates between the logarithm
  (\(\beta\to0\)) and, after an affine normalization, the identity
  (\(\beta\to\infty\)), with explicit error bounds (Proposition
  \ref{prop:interpolation}). In this sense \(\beta\) plays the role that
  the power parameter plays in the Box--Cox family.
\item
  \emph{General superpositions.} The construction extends to
  \(\alpha\mathrm{e}^{px}-\beta\mathrm{e}^{-qx}\) with different rates,
  which gives the two tails different weights (Section \ref{general}).
\item
  \emph{Distribution theory.} When the transformed variable is Gaussian
  we give density, distribution function, quantiles and moments of all
  orders, identify the distribution as a Johnson \(S_U\) distribution
  with location zero, and show that the probability of a non-positive
  value is \(\Phi(\gamma)\) with \(\gamma\) Johnson's asymmetry
  parameter (Section \ref{distribution}).
\item
  \emph{Identification and likelihood inference.} In a model with a free
  location only the product \(\alpha\beta\) is identified (Theorem
  \ref{thm:ident}). With the normalization \(\alpha=1\) we derive the
  profile likelihood and score, equivariance of the estimator, and the
  limits of the profile likelihood, which nest the normal and log-normal
  models; with exact zeros in the sample the likelihood is unbounded
  (Section \ref{inference}).
\item
  \emph{Dependent data.} Least squares estimation of \(\beta\) on the
  transformed scale is degenerate; the Jacobian must be included
  (Section \ref{dependent}).
\end{enumerate}

Two remarks on terminology and novelty are in order. First, we call
\(\sinh_{(\alpha,\beta)}\) the \emph{generalized hyperbolic sine}. This
should not be confused with the generalized hyperbolic functions of
Ungar (1982), which generalize in a different direction, nor with the
generalized hyperbolic distributions originating with Barndorff-Nielsen
(1977). Second, by Proposition \ref{prop:canonical} the inverse
\(\sinh^{-1}_{(\alpha,\beta)}\) equals the transformation
\(\sinh^{-1}(y/\lambda)\) of Johnson (1949) plus an additive constant,
and it is an affine map of the transformation
\(h_{\theta}(y)=\sinh^{-1}(\theta y)/\theta\) of Burbidge et al.
(1988)\footnote{The function \(h_{\theta}(y)\) is denoted
  \(g(y,\theta)\) in their paper.}: with \(\theta=1/\lambda\), and
\(\lambda=2\sqrt{\alpha\beta}\) here, \[
\sinh^{-1}_{(\alpha,\beta)}(y)=\theta\,h_{\theta}(y)+\tfrac12\log\!\left(\frac{\beta}{\alpha}\right).
\] The transformation is therefore not new as a function. What the
superposition view adds is a parametrization in which the logarithm is a
nested limiting case, in which the transformed variable is directly
comparable with \(\log y\) for large \(y\), in which moments follow from
the binomial theorem, and from which the extension to unequal rates is
immediate; and it leads to identification and likelihood results that we
have not found stated in this form.

\section{The hyperbolic sine as a
superposition}\label{the-hyperbolic-sine-as-a-superposition}

The hyperbolic sine \(\sinh:\mathbb{R}\to\mathbb{R}\), \begin{equation}
\sinh(x)=\frac{\mathrm{e}^{x}-\mathrm{e}^{-x}}{2}, \label{eq:sinh}
\end{equation} is a strictly increasing bijection with inverse
\begin{equation}
\sinh^{-1}(y)=\log\!\left(y+\sqrt{y^{2}+1}\right),\qquad y\in\mathbb{R}. \label{eq:asinh}
\end{equation} The inverse is odd, passes through the origin with slope
one, and satisfies \(\sinh^{-1}(y)-\log y\to\log 2\) as \(y\to\infty\).
We shall repeatedly use the elementary bounds, valid for all
\(u\in\mathbb{R}\), \begin{equation}
\bigl|\sinh^{-1}(u)-u\bigr|\le\frac{|u|^{3}}{6},\qquad
0<\log\!\left(\frac{1+\sqrt{1+\varepsilon}}{2}\right)\le\frac{\varepsilon}{4}
\quad(\varepsilon>0). \label{eq:bounds}
\end{equation} The first follows from
\(u-\sinh^{-1}(u)=\int_{0}^{u}\bigl(1-(1+t^{2})^{-1/2}\bigr)\,\mathrm{d}t\)
and \(0\le 1-(1+t^{2})^{-1/2}\le t^{2}/2\); the second from
\(1<\sqrt{1+\varepsilon}\le 1+\varepsilon/2\) and \(\log(1+v)\le v\).

Equation \eqref{eq:sinh} exhibits \(\sinh\) as a convex combination,
with weights \(\tfrac12\) and \(\tfrac12\), of the two functions
\(\mathrm{e}^{x}\) and \(-\mathrm{e}^{-x}\). The first dominates as
\(x\to\infty\) and is responsible for the logarithmic behaviour of the
inverse on the right; the second dominates as \(x\to-\infty\) and is
responsible for the mirrored logarithmic behaviour on the left. The
shape of the inverse is thus determined by how the two exponentials are
weighted against each other.

\section{The generalized hyperbolic sine}\label{family}

\subsection{Definition and inverse}\label{definition-and-inverse}

\begin{definition}\label{def:gsinh}
For $\alpha\ge0$ and $\beta\ge0$ the \emph{generalized hyperbolic sine} is
the function $\sinh_{(\alpha,\beta)}:\mathbb{R}\to\mathbb{R}$,
\begin{equation}
\sinh_{(\alpha,\beta)}(x)=\alpha\,\mathrm{e}^{x}-\beta\,\mathrm{e}^{-x}. \label{eq:gsinh}
\end{equation}
\end{definition}

For \(\alpha=\beta=\tfrac12\) this is the ordinary hyperbolic sine. Two
one-parameter subfamilies are of particular interest: the convex case
\(\beta=1-\alpha\), \(0\le\alpha\le1\), and the case \(\alpha=1\),
\(\sinh_{(1,\beta)}(x)=\mathrm{e}^{x}-\beta\mathrm{e}^{-x}\). Section
\ref{inference} shows that the latter is the relevant one for
statistical purposes.

\begin{theorem}[Inverse]\label{thm:inverse}
Let $\alpha\ge0$, $\beta\ge0$.
\begin{enumerate}
\item If $\alpha>0$ and $\beta>0$, then $\sinh_{(\alpha,\beta)}$ is a strictly increasing
      real-analytic bijection of $\mathbb{R}$ onto $\mathbb{R}$, with inverse
      \begin{equation}
      \sinh^{-1}_{(\alpha,\beta)}(y)=\log\!\left(\frac{y+\sqrt{y^{2}+4\alpha\beta}}{2\alpha}\right)
      =\log\!\left(\frac{2\beta}{\sqrt{y^{2}+4\alpha\beta}-y}\right),
      \qquad y\in\mathbb{R}. \label{eq:gasinh}
      \end{equation}
\item If $\alpha>0$ and $\beta=0$, then $\sinh_{(\alpha,\beta)}$ is a bijection of $\mathbb{R}$ onto
      $(0,\infty)$ with inverse $\sinh^{-1}_{(\alpha,0)}(y)=\log y-\log\alpha$.
\item If $\alpha=0$ and $\beta>0$, then $\sinh_{(\alpha,\beta)}$ is a bijection of $\mathbb{R}$ onto
      $(-\infty,0)$ with inverse
      $\sinh^{-1}_{(0,\beta)}(y)=\log\beta-\log(-y)$.
\item If $\alpha=\beta=0$, then $\sinh_{(\alpha,\beta)}\equiv0$ and there is no inverse.
\end{enumerate}
Cases 2 and 3 are limits of \eqref{eq:gasinh}: for fixed $y>0$,
$\sinh^{-1}_{(\alpha,\beta)}(y)\to\log y-\log\alpha$ as $\beta\to0$, and for fixed $y<0$,
$\sinh^{-1}_{(\alpha,\beta)}(y)\to\log\beta-\log(-y)$ as $\alpha\to0$.
\end{theorem}

\begin{proof}
Let $\alpha,\beta>0$. Since $\sinh_{(\alpha,\beta)}'(x)=\alpha\mathrm{e}^{x}+\beta\mathrm{e}^{-x}>0$ the
function is strictly increasing, and $\sinh_{(\alpha,\beta)}(x)\to\pm\infty$ as
$x\to\pm\infty$, so it maps $\mathbb{R}$ onto $\mathbb{R}$. Put $z=\mathrm{e}^{x}>0$. The equation
$y=\alpha z-\beta/z$ is equivalent to $\alpha z^{2}-yz-\beta=0$, whose
unique positive root is $z=\bigl(y+\sqrt{y^{2}+4\alpha\beta}\bigr)/(2\alpha)$;
taking logarithms gives the first expression in \eqref{eq:gasinh}, and
multiplying numerator and denominator by $\sqrt{y^{2}+4\alpha\beta}-y$ gives
the second. Cases 2--4 are immediate from \eqref{eq:gsinh}. For the limits,
the first expression gives case 2 since $\sqrt{y^{2}+4\alpha\beta}\to y$ for
$y>0$, and the second expression gives case 3 since
$\sqrt{y^{2}+4\alpha\beta}-y\to-2y$ for $y<0$.
\end{proof}

\begin{remark}
The two expressions in \eqref{eq:gasinh} are algebraically identical, but
the first suffers from loss of significant digits in floating-point arithmetic (cancellation) for large negative $y$ and the second
for large positive $y$; numerically one should use the first for $y\ge0$ and
the second for $y<0$\footnote{In the first expression in \eqref{eq:gasinh}, when $y$ is large negative, $\sqrt{y^2+4\alpha\beta}$ is almost equal to $|y|=-y$, so that the numerator $y+\sqrt{y^2+4\alpha\beta}$ is a difference between two almost identical numbers. The true result is a small positive number, approximately $2\alpha\beta/|y|$ (using a Taylor approx.), but a computer will only calculate it with the few significant digits that are available.}.
\end{remark}

\subsection{Canonical form}\label{canonical-form}

From here on \(\alpha>0\) and \(\beta>0\) unless stated otherwise.
Define \begin{equation}
\lambda=2\sqrt{\alpha\beta}>0,\qquad
\tau=\tfrac12\log\!\left(\frac{\beta}{\alpha}\right)\in\mathbb{R}. \label{eq:lamtau}
\end{equation} The map \((\alpha,\beta)\mapsto(\lambda,\tau)\) is a
bijection of \((0,\infty)^{2}\) onto \((0,\infty)\times\mathbb{R}\) with
inverse \(\alpha=\tfrac12\lambda\mathrm{e}^{-\tau}\),
\(\beta=\tfrac12\lambda\mathrm{e}^{\tau}\).

\begin{proposition}[Canonical form]\label{prop:canonical}
For all $x,y\in\mathbb{R}$,
\begin{equation}
\sinh_{(\alpha,\beta)}(x)=\lambda\,\sinh(x-\tau),\qquad
\sinh^{-1}_{(\alpha,\beta)}(y)=\tau+\sinh^{-1}\!\left(\frac{y}{\lambda}\right). \label{eq:canonical}
\end{equation}
Consequently
$\{\sinh_{(\alpha,\beta)}:\alpha,\beta>0\}=\{x\mapsto\lambda\sinh(x-\tau):\lambda>0,\tau\in\mathbb{R}\}$:
the family is the orbit of $\sinh$ under translations of the argument and
positive scalings of the value.
\end{proposition}

\begin{proof}
$\lambda\sinh(x-\tau)=\tfrac12\lambda\mathrm{e}^{-\tau}\mathrm{e}^{x}-\tfrac12\lambda\mathrm{e}^{\tau}\mathrm{e}^{-x}
=\alpha\mathrm{e}^{x}-\beta\mathrm{e}^{-x}$. Solving $y=\lambda\sinh(x-\tau)$ for $x$ gives
the second identity.
\end{proof}

The parameter \(\lambda\) is a scale parameter measured in the units of
\(y\): for \(|y|\ll\lambda\) the transformation is approximately linear
and for \(|y|\gg\lambda\) it is approximately logarithmic. The parameter
\(\tau\) is the value of the inverse at zero.

\begin{corollary}[Identities]\label{cor:identities}
For all $y,t\in\mathbb{R}$ and $c>0$:
\begin{enumerate}
\item \emph{Translation:}
      $\sinh^{-1}_{(\alpha\mathrm{e}^{t},\,\beta\mathrm{e}^{-t})}(y)=\sinh^{-1}_{(\alpha,\beta)}(y)-t$.
\item \emph{Scaling:}
      $\sinh^{-1}_{(\alpha,\beta)}(cy)=\sinh^{-1}_{(\alpha/c,\,\beta/c)}(y)$; in particular
      $\sinh^{-1}_{(1,c^{2}\beta)}(cy)=\sinh^{-1}_{(1,\beta)}(y)+\log c$.
\item \emph{Pseudo-oddness:}
      $\sinh^{-1}_{(\alpha,\beta)}(-y)=-\sinh^{-1}_{(\beta,\alpha)}(y)$.
\item \emph{Reflection:}
      $\sinh^{-1}_{(\alpha,\beta)}(y)+\sinh^{-1}_{(\alpha,\beta)}(-y)=\log(\beta/\alpha)$; in particular
      $\sinh^{-1}_{(1,\beta)}(y)+\sinh^{-1}_{(1,\beta)}(-y)=\log\beta$.
\end{enumerate}
\end{corollary}

\begin{proof}
In terms of $(\lambda,\tau)$: replacing $(\alpha,\beta)$ by
$(\alpha\mathrm{e}^{t},\beta\mathrm{e}^{-t})$ leaves $\lambda$ unchanged and replaces $\tau$
by $\tau-t$; replacing $(\alpha,\beta)$ by $(\alpha/c,\beta/c)$ leaves
$\tau$ unchanged and replaces $\lambda$ by $\lambda/c$; interchanging
$\alpha$ and $\beta$ leaves $\lambda$ unchanged and replaces $\tau$ by
$-\tau$. All four statements now follow from \eqref{eq:canonical} and the
oddness of $\sinh^{-1}$. The special case in 2 combines 2 with 1
for $t=-\log c$.
\end{proof}

\subsection{Analytic properties}\label{analytic-properties}

\begin{proposition}\label{prop:analytic}
The function $g=\sinh^{-1}_{(\alpha,\beta)}$ has the following properties.
\begin{enumerate}
\item $g(0)=\tau=\tfrac12\log(\beta/\alpha)$; in particular $g$ passes
      through the origin if and only if $\alpha=\beta$.
\item $g'(y)=\bigl(y^{2}+4\alpha\beta\bigr)^{-1/2}
      =\bigl(y^{2}+\lambda^{2}\bigr)^{-1/2}$, with maximum $1/\lambda$ at
      $y=0$.
\item $g''(y)=-y\,\bigl(y^{2}+\lambda^{2}\bigr)^{-3/2}$; hence $g$ is
      strictly convex on $(-\infty,0)$, strictly concave on $(0,\infty)$,
      and has its only inflection point at $y=0$.
\item As $y\to\infty$,
      $g(y)=\log y-\log\alpha+\alpha\beta\,y^{-2}+O(y^{-4})$, and as
      $y\to-\infty$,
      $g(y)=\log\beta-\log(-y)-\alpha\beta\,y^{-2}+O(y^{-4})$.
\item As $y\to0$,
      $g(y)=\tau+y/\lambda-y^{3}/(6\lambda^{3})+O(y^{5})$.
\end{enumerate}
\end{proposition}

\begin{proof}
Items 1--3 and 5 follow from \eqref{eq:canonical} and the corresponding
properties of $\sinh^{-1}$. For 4 and $y>0$, write
$g(y)=\log(y/\alpha)+\log\bigl(\tfrac12+\tfrac12\sqrt{1+\varepsilon}\bigr)$
with $\varepsilon=4\alpha\beta/y^{2}$ and expand; the case $y\to-\infty$
follows from pseudo-oddness.
\end{proof}

\begin{figure}[htbp]

{\centering \includegraphics[width=0.85\linewidth]{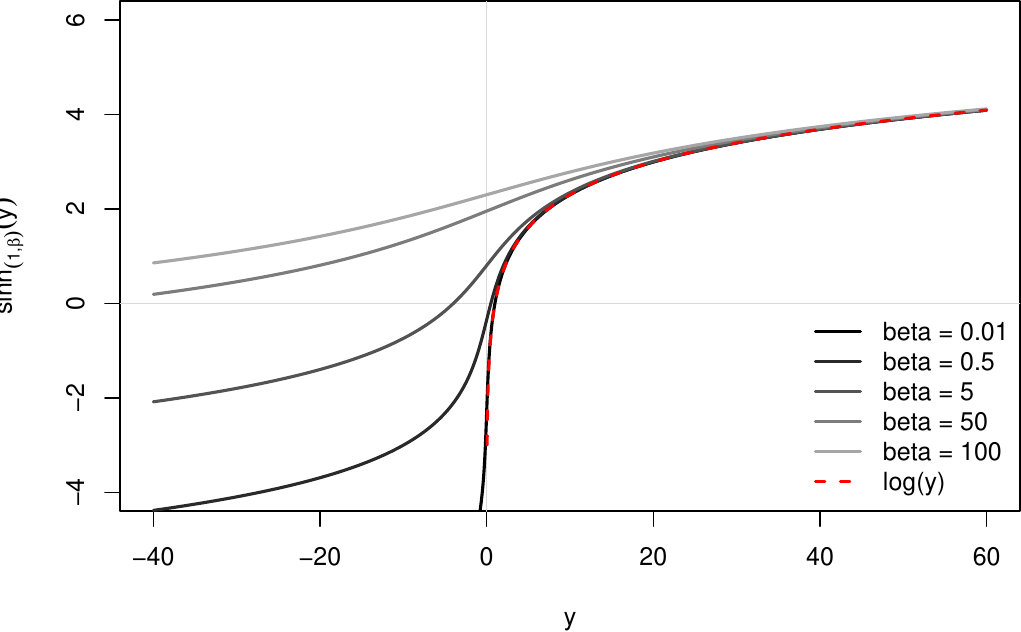} 

}

\caption{The logarithm (dashed) and $\sinh^{-1}_{(1,\beta)}$ for $\beta = 0.01$, $0.5$, $5$, $50$ and $100$. \label{fig:beta}}\label{fig:fig-beta}
\end{figure}

The derivative depends on \((\alpha,\beta)\) only through the product
\(\alpha\beta\), and for \(\alpha=1\) the transformation is
asymptotically equal to the logarithm itself, not merely to the
logarithm plus a constant. Table \ref{tab:properties} compares with the
ordinary inverse hyperbolic sine, and Figure \ref{fig:beta} shows
\(\sinh^{-1}_{(1,\beta)}\) for a range of values of \(\beta\).

\begin{table}[htbp]
\centering
\caption{Properties of the inverse hyperbolic sine and its generalization.}
\label{tab:properties}
\renewcommand{\arraystretch}{1.5}
\begin{tabular}{lll}
\toprule
 & $\sinh^{-1}$ & $\sinh^{-1}_{(\alpha,\beta)}$ \\
\midrule
Value at $y=0$ & $0$ & $\tfrac12\log(\beta/\alpha)$ \\
Symmetry & $\sinh^{-1}(-y)=-\sinh^{-1}(y)$ &
  $\sinh^{-1}_{(\alpha,\beta)}(-y)=-\sinh^{-1}_{(\beta,\alpha)}(y)$ \\
Derivative & $1/\sqrt{y^{2}+1}$ & $1/\sqrt{y^{2}+4\alpha\beta}$ \\
Derivative at $y=0$ & $1$ & $1/(2\sqrt{\alpha\beta})$ \\
Deviation from $\log y$, $y\to\infty$ & $\log 2$ & $\log(1/\alpha)$ \\
\bottomrule
\end{tabular}
\end{table}

\subsection{Interpolation between the logarithm and the
identity}\label{interpolation-between-the-logarithm-and-the-identity}

The Box--Cox family contains the logarithm and the identity as the
special cases of power zero and power one. The present family contains
both as limits.

\begin{proposition}[Interpolation]\label{prop:interpolation}
\begin{enumerate}
\item \emph{Logarithmic limit.} For every $y>0$,
      \[
      0<\sinh^{-1}_{(\alpha,\beta)}(y)-\bigl(\log y-\log\alpha\bigr)\le\frac{\alpha\beta}{y^{2}} ,
      \]
      so that $\sinh^{-1}_{(\alpha,\beta)}(y)\to\log y-\log\alpha$ as $\beta\to0$, uniformly on
      $[y_{0},\infty)$ for every $y_{0}>0$.
\item \emph{Linear limit.} For every $y\in\mathbb{R}$,
      \[
      \Bigl|\lambda\bigl(\sinh^{-1}_{(\alpha,\beta)}(y)-\tau\bigr)-y\Bigr|\le\frac{|y|^{3}}{6\lambda^{2}} ,
      \]
      so that $\lambda\bigl(\sinh^{-1}_{(\alpha,\beta)}(y)-\tau\bigr)\to y$ as
      $\lambda\to\infty$, uniformly on compact sets. For $\alpha=1$ this
      reads
      $\bigl|2\sqrt\beta\,\bigl(\sinh^{-1}_{(1,\beta)}(y)-\tfrac12\log\beta\bigr)-y\bigr|
      \le|y|^{3}/(24\beta)$.
\end{enumerate}
\end{proposition}

\begin{proof}
For 1, $\sinh^{-1}_{(\alpha,\beta)}(y)-\log(y/\alpha)
=\log\bigl(\tfrac12+\tfrac12\sqrt{1+\varepsilon}\bigr)$ with
$\varepsilon=4\alpha\beta/y^{2}$, and the second bound in \eqref{eq:bounds}
applies. For 2, $\lambda(\sinh^{-1}_{(\alpha,\beta)}(y)-\tau)=\lambda\sinh^{-1}(y/\lambda)$ by
\eqref{eq:canonical}, and the first bound in \eqref{eq:bounds} applies with
$u=y/\lambda$.
\end{proof}

Since an affine map of the transformed variable is immaterial in a model
with free location and scale, Proposition \ref{prop:interpolation} says
that the model based on \(\sinh^{-1}_{(1,\beta)}\) approaches the
log-linear model as \(\beta\to0\) (for positive data) and the linear
model as \(\beta\to\infty\). Section \ref{inference} makes this precise
for the likelihood.

\subsection{Variance stabilization}\label{variance-stabilization}

The original rationale for the logarithm is that it stabilizes the
variance of a variable whose standard deviation is proportional to its
level. The corresponding statement here is the following.

\begin{proposition}[Variance stabilization]\label{prop:varstab}
Let $\lambda>0$. A continuously differentiable function $h:\mathbb{R}\to\mathbb{R}$
satisfies $h'(y)=c\,(y^{2}+\lambda^{2})^{-1/2}$ for some constant $c>0$ if
and only if $h=a+c\,\sinh^{-1}_{(\alpha,\beta)}$ for some $a\in\mathbb{R}$ and some $\alpha,\beta>0$
with $4\alpha\beta=\lambda^{2}$.
\end{proposition}

\begin{proof}
Integrate, and use item 2 of Proposition \ref{prop:analytic}.
\end{proof}

By the delta method, \(\sinh^{-1}_{(\alpha,\beta)}\) therefore
stabilizes the variance of a variable whose standard deviation is
proportional to \(\sqrt{y^{2}+\lambda^{2}}\), and up to affine maps it
is the only transformation that does. The assumption is a natural
extension of the one behind the logarithm: the variability is
proportional to \(|y|\) when \(|y|\) is large, irrespective of sign, but
it does not vanish as \(y\) approaches zero; the floor is determined by
\(\lambda\).

\section{Superpositions with different rates}\label{general}

The two exponentials in \eqref{eq:gsinh} have rates \(1\) and \(-1\). A
common rate \(p\) merely rescales the argument,
\(\alpha\mathrm{e}^{px}-\beta\mathrm{e}^{-px}=\sinh_{(\alpha,\beta)}(px)\).
Different rates give a genuinely larger family.

\begin{definition}\label{def:pq}
For $\alpha,\beta,p,q>0$ let $s(x)=\alpha\,\mathrm{e}^{px}-\beta\,\mathrm{e}^{-qx}$,
$x\in\mathbb{R}$.
\end{definition}

\begin{theorem}\label{thm:pq}
The function $s$ of Definition \ref{def:pq} is a strictly increasing
real-analytic bijection of $\mathbb{R}$ onto $\mathbb{R}$. Its inverse $g=s^{-1}$ satisfies:
\begin{enumerate}
\item $g'(y)=\bigl(p\,\alpha\,\mathrm{e}^{p\,g(y)}+q\,\beta\,\mathrm{e}^{-q\,g(y)}\bigr)^{-1}$;
\item $g(0)=(p+q)^{-1}\log(\beta/\alpha)$;
\item $g(y)=p^{-1}\log(y/\alpha)+o(1)$ as $y\to\infty$ and
      $g(y)=-q^{-1}\log(-y/\beta)+o(1)$ as $y\to-\infty$;
\item if $q=p$, then $g(y)=p^{-1}\sinh^{-1}_{(\alpha,\beta)}(y)$; if $q/p\in\{2,\tfrac12\}$ or
      $q/p\in\{3,\tfrac13\}$, then $g$ is given by the logarithm of the
      positive root of a cubic, respectively quartic, polynomial and is
      expressible in radicals.
\end{enumerate}
\end{theorem}

\begin{proof}
$s'(x)=p\alpha\mathrm{e}^{px}+q\beta\mathrm{e}^{-qx}>0$ and $s(x)\to\pm\infty$ as
$x\to\pm\infty$, which gives the bijection; 1 is the inverse function rule.
For 2, $s(x)=0$ if and only if $\alpha\mathrm{e}^{px}=\beta\mathrm{e}^{-qx}$. For 3, as
$y\to\infty$ we have $x=g(y)\to\infty$ and
$y=\alpha\mathrm{e}^{px}\bigl(1-(\beta/\alpha)\mathrm{e}^{-(p+q)x}\bigr)$, so
$\log y=\log\alpha+px+o(1)$; the left tail is analogous. For 4 with
$q=2p$, put $z=\mathrm{e}^{px}$ to get $\alpha z^{3}-yz^{2}-\beta=0$; with $q=p/2$,
put $w=\mathrm{e}^{px/2}$ to get $\alpha w^{3}-yw-\beta=0$; the cases
$q/p\in\{3,\tfrac13\}$ give quartics in the same way. Each of these
polynomials has exactly one positive root, because $s$ is a bijection.
\end{proof}

\begin{figure}[htbp]

{\centering \includegraphics[width=0.85\linewidth]{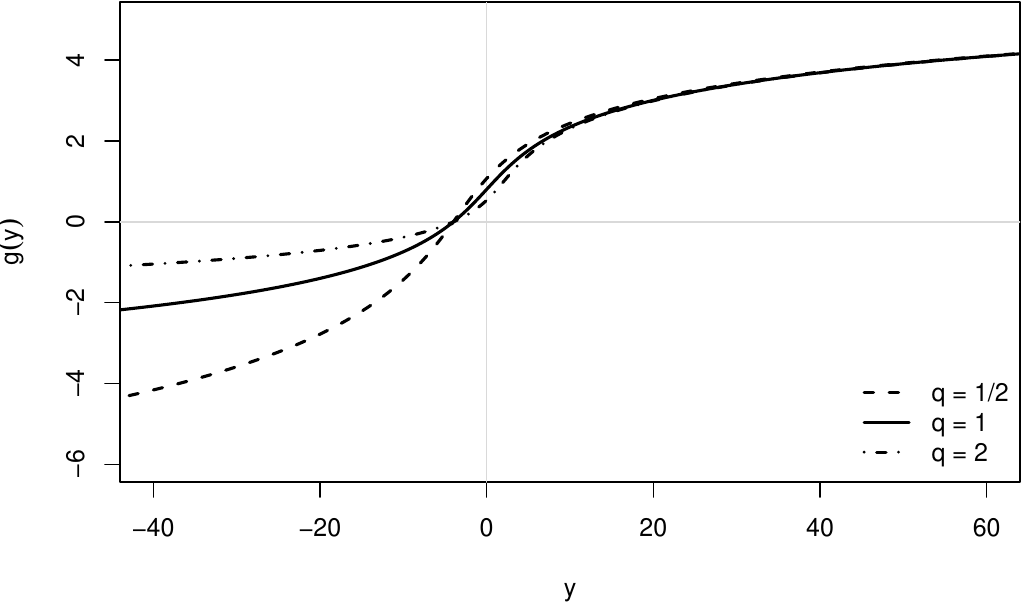} 

}

\caption{The inverse of $s(x)=\mathrm{e}^{x}-\beta\,\mathrm{e}^{-qx}$ for $\beta=5$ and $q=\tfrac12$, $1$ and $2$. For $q=1$ this is $\sinh^{-1}_{(1,5)}$. \label{fig:pq}}\label{fig:fig-pq}
\end{figure}

Thus \(g\) behaves like \(p^{-1}\log y\) in the right tail and like
\(-q^{-1}\log|y|\) in the left tail: the ratio \(q/p\) controls how
differently large negative and large positive values are compressed.
Figure \ref{fig:pq} illustrates. In general \(g\) has no closed form,
but since \(s\) is explicit, increasing and smooth, \(g(y)\) is easily
computed numerically, for instance by Newton--Raphson iterations started
from the asymptotic approximations in item 3 of Theorem \ref{thm:pq}, or
by a so-called bracketing root-finder that brackets the solution, such
as Brent's method. Graphs, densities and likelihoods are obtained
directly from \(s\) and \(s'\).

\begin{remark}[Further superpositions]\label{rem:further}
(a) Any finite sum
$\sum_{i}\alpha_{i}\mathrm{e}^{p_{i}x}-\sum_{j}\beta_{j}\mathrm{e}^{-q_{j}x}$ with all
coefficients and rates positive, and at least one term of each kind, is
again a strictly increasing bijection of $\mathbb{R}$ onto $\mathbb{R}$, by the same
argument; the tails of its inverse are governed by the largest rates
$\max_{i}p_{i}$ and $\max_{j}q_{j}$.
(b) The \emph{cosh-type} superposition $\alpha\mathrm{e}^{px}+\beta\mathrm{e}^{-qx}$, with
a plus sign between the two terms, is strictly convex with a unique minimum
and is therefore not injective. Like $\cosh$, and unlike $\sinh$, it has an
inverse only on each side of the minimum, and it does not provide a
transformation of the real line.
\end{remark}

The remainder of the paper concentrates on the case \(p=q=1\), for which
everything is explicit. The distributional and inferential results for
general \((p,q)\) are collected in Remarks \ref{rem:pqdist} and
\ref{rem:pqinf}.

\section{Distribution theory}\label{distribution}

Throughout this section \(x\sim N(\mu,\sigma^{2})\), \(\alpha,\beta>0\),
and \(y=\sinh_{(\alpha,\beta)}(x)\). We write \(\varphi\) and \(\Phi\)
for the standard normal density and distribution function and
\(z_{u}=\Phi^{-1}(u)\).

\subsection{Density, distribution function and
quantiles}\label{density-distribution-function-and-quantiles}

\begin{theorem}[Density]\label{thm:density}
The random variable $y$ has support $\mathbb{R}$ and density
\begin{equation}
f_{y}(y)=\frac{1}{\sigma\sqrt{2\pi\,(y^{2}+4\alpha\beta)}}
\exp\!\left\{-\frac{1}{2\sigma^{2}}\Bigl(\sinh^{-1}_{(\alpha,\beta)}(y)-\mu\Bigr)^{2}\right\},
\qquad y\in\mathbb{R}. \label{eq:density}
\end{equation}
\end{theorem}

\begin{proof}
$\sinh_{(\alpha,\beta)}$ is a strictly increasing $C^{1}$ bijection of $\mathbb{R}$ onto $\mathbb{R}$, so
$f_{y}(y)=\sigma^{-1}\varphi\bigl((\sinh^{-1}_{(\alpha,\beta)}(y)-\mu)/\sigma\bigr)\,
\tfrac{\mathrm{d}}{\mathrm{d}y}\sinh^{-1}_{(\alpha,\beta)}(y)$, and item 2 of Proposition \ref{prop:analytic}
gives the Jacobian.
\end{proof}

\begin{corollary}\label{cor:cdf}
\begin{enumerate}
\item The distribution function is
      $F_{y}(y)=\Phi\bigl((\sinh^{-1}_{(\alpha,\beta)}(y)-\mu)/\sigma\bigr)$.
\item The $u$-quantile is $\sinh_{(\alpha,\beta)}(\mu+\sigma z_{u})$; in particular the
      median is $\sinh_{(\alpha,\beta)}(\mu)=\alpha\mathrm{e}^{\mu}-\beta\mathrm{e}^{-\mu}$.
\item The probability of a non-positive value is
      \begin{equation}
      \mathbb{P}(y\le0)=\Phi\!\left(\frac{\tau-\mu}{\sigma}\right)
      =\Phi\!\left(\frac{\tfrac12\log(\beta/\alpha)-\mu}{\sigma}\right).
      \label{eq:pneg}
      \end{equation}
\end{enumerate}
\end{corollary}

\begin{proof}
Monotonicity of $\sinh_{(\alpha,\beta)}$ gives 1 and 2; 3 is 1 at $y=0$ with
$\sinh^{-1}_{(\alpha,\beta)}(0)=\tau$.
\end{proof}

\begin{figure}[htbp]

{\centering \includegraphics[width=0.85\linewidth]{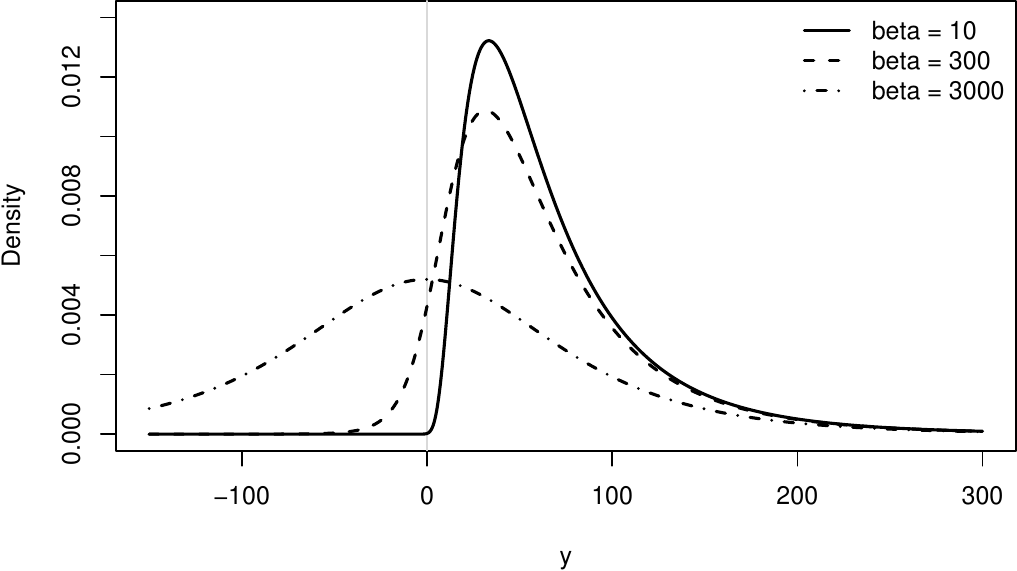} 

}

\caption{The density \eqref{eq:density} for $\alpha=1$, $\mu=4$, $\sigma=0.7$ and $\beta=10$, $300$ and $3000$. The probability of a non-positive value, \eqref{eq:pneg}, is $0.002\%$, $5.0\%$ and $50.2\%$ respectively. \label{fig:density}}\label{fig:fig-density}
\end{figure}

Simulation from the distribution is immediate from item 2. Figure
\ref{fig:density} shows the density for three values of \(\beta\).

\subsection{Moments}\label{moments}

\begin{proposition}[Moments]\label{prop:moments}
All moments of $y$ are finite, and for $k=1,2,\dots$
\begin{equation}
\mathbb{E}\bigl(y^{k}\bigr)=\sum_{j=0}^{k}\binom{k}{j}\alpha^{j}(-\beta)^{k-j}
\exp\!\left\{(2j-k)\mu+\tfrac12(2j-k)^{2}\sigma^{2}\right\}. \label{eq:moments}
\end{equation}
In particular, with $m=\mu-\tau$,
\begin{align}
\mathbb{E}(y)&=\mathrm{e}^{\sigma^{2}/2}\bigl(\alpha\mathrm{e}^{\mu}-\beta\mathrm{e}^{-\mu}\bigr)
      =\mathrm{e}^{\sigma^{2}/2}\,\sinh_{(\alpha,\beta)}(\mu)
      =\lambda\,\mathrm{e}^{\sigma^{2}/2}\sinh(m), \label{eq:mean}\\
\mathbb{V}(y)&=\bigl(\mathrm{e}^{2\sigma^{2}}-\mathrm{e}^{\sigma^{2}}\bigr)
      \bigl(\alpha^{2}\mathrm{e}^{2\mu}+\beta^{2}\mathrm{e}^{-2\mu}\bigr)
      +2\alpha\beta\bigl(\mathrm{e}^{\sigma^{2}}-1\bigr) \nonumber\\
     &=\tfrac12\lambda^{2}\bigl(\mathrm{e}^{\sigma^{2}}-1\bigr)
      \bigl(\mathrm{e}^{\sigma^{2}}\cosh(2m)+1\bigr). \label{eq:variance}
\end{align}
\end{proposition}

\begin{proof}
By the binomial theorem
$y^{k}=\sum_{j}\binom{k}{j}\alpha^{j}(-\beta)^{k-j}\mathrm{e}^{(2j-k)x}$, and
$\mathbb{E}\,\mathrm{e}^{rx}=\exp(r\mu+\tfrac12r^{2}\sigma^{2})$ for every real $r$. This
gives \eqref{eq:moments}, and \eqref{eq:mean} is the case $k=1$. For $k=2$,
$\mathbb{E}(y^{2})=\mathrm{e}^{2\sigma^{2}}(\alpha^{2}\mathrm{e}^{2\mu}+\beta^{2}\mathrm{e}^{-2\mu})-2\alpha\beta$,
and subtracting $\mathbb{E}(y)^{2}
=\mathrm{e}^{\sigma^{2}}(\alpha^{2}\mathrm{e}^{2\mu}+\beta^{2}\mathrm{e}^{-2\mu}-2\alpha\beta)$
gives the first form of \eqref{eq:variance}. The forms in $(\lambda,m)$
follow from $\alpha\mathrm{e}^{\mu}=\tfrac12\lambda\mathrm{e}^{m}$,
$\beta\mathrm{e}^{-\mu}=\tfrac12\lambda\mathrm{e}^{-m}$.
\end{proof}

For \(\alpha=1\) and \(\beta\to0\) the expressions reduce to the moments
of the log-normal distribution. Equation \eqref{eq:mean} has a practical
consequence for retransformation (cf. Duan 1983), treated in Remark
\ref{rem:retrans}.

\begin{proposition}\label{prop:mgf}
$\mathbb{E}\,\mathrm{e}^{ty}=\infty$ for every $t\neq0$.
\end{proposition}

\begin{proof}
For $t>0$ and $x\ge0$, $ty\ge t\alpha\mathrm{e}^{x}-t\beta$, and
$\mathbb{E}\bigl[\exp(t\alpha\mathrm{e}^{x})\mathbf{1}\{x\ge0\}\bigr]=\infty$ because
$\exp(t\alpha\mathrm{e}^{x})\varphi((x-\mu)/\sigma)\to\infty$ as $x\to\infty$. For
$t<0$ apply the same argument to $-y=\beta\mathrm{e}^{-x}-\alpha\mathrm{e}^{x}$ and
$x\to-\infty$.
\end{proof}

The distribution thus has moments of all orders but no moment generating
function, like the log-normal distribution; both tails are of log-normal
type.

\begin{remark}[Retransformation]\label{rem:retrans}
If a model is fitted on the transformed scale and predictions are wanted on
the original scale, then $\sinh_{(\alpha,\beta)}(\hat\mu)$ estimates the median of $y$, not
its mean. Under normality the mean is obtained by multiplying by
$\mathrm{e}^{\sigma^{2}/2}$, exactly as for the logarithm, by \eqref{eq:mean}; no
nonparametric retransformation such as the smearing estimate of Duan (1983)
is needed. Note that the multiplicative correction applies to
$\sinh_{(\alpha,\beta)}(\mu)$, which may be negative.
\end{remark}

\subsection{\texorpdfstring{Relation to Johnson's \(S_U\)
distribution}{Relation to Johnson's S\_U distribution}}\label{johnson}

Johnson (1949) defined the \(S_U\) distribution with parameters
\((\gamma,\xi,\delta,\lambda)\), \(\delta>0\), \(\lambda>0\), as the
distribution of \[
Y=\xi+\lambda\sinh\!\left(\frac{Z-\gamma}{\delta}\right),\qquad Z\sim N(0,1),
\] with density \[
f_{Y}(y)=\frac{\delta}{\sqrt{2\pi\,\bigl(\lambda^{2}+(y-\xi)^{2}\bigr)}}
\exp\!\left\{-\tfrac12\Bigl(\gamma+\delta\sinh^{-1}\!\Bigl(\frac{y-\xi}{\lambda}\Bigr)\Bigr)^{2}\right\}.
\] Here \(\xi\) is a location and \(\lambda\) a scale parameter,
\(\gamma\) governs the asymmetry and \(\delta\) the tail weight.

\begin{theorem}\label{thm:johnson}
The random variable $y=\sinh_{(\alpha,\beta)}(x)$, $x\sim N(\mu,\sigma^{2})$, has Johnson's
$S_U$ distribution with parameters
\begin{equation}
(\gamma,\xi,\delta,\lambda)
=\left(\frac{\tau-\mu}{\sigma},\;0,\;\frac{1}{\sigma},\;2\sqrt{\alpha\beta}\right).
\label{eq:johnsonpar}
\end{equation}
Conversely, every $S_U$ distribution with $\xi=0$ arises in this way, for
instance with $\alpha=1$, $\beta=\lambda^{2}/4$, $\sigma=1/\delta$ and
$\mu=\log(\lambda/2)-\gamma/\delta$.
\end{theorem}

\begin{proof}
Write $x=\mu+\sigma Z$. By \eqref{eq:canonical},
$y=\lambda\sinh(\mu+\sigma Z-\tau)=\lambda\sinh\bigl((Z-\gamma)/\delta\bigr)$
with $\delta=1/\sigma$ and $\gamma=(\tau-\mu)/\sigma$. For the converse, with
$\alpha=1$ and $\beta=\lambda^{2}/4$ we have $\tau=\log(\lambda/2)$, and the
stated $\mu,\sigma$ invert \eqref{eq:johnsonpar}.
\end{proof}

Combining \eqref{eq:pneg} and \eqref{eq:johnsonpar} gives a direct
interpretation of Johnson's asymmetry parameter in the present setting:
\begin{equation}
\mathbb{P}(y\le0)=\Phi(\gamma). \label{eq:pneggamma}
\end{equation} The model in Theorem \ref{thm:density} is therefore the
three-parameter subfamily of \(S_U\) with location zero, parametrized by
a scale \(\lambda\), the probability \(\Phi(\gamma)\) of a non-positive
value, and the dispersion \(\sigma=1/\delta\) on the transformed scale.
The quantities \(\gamma\) and \(\delta\) are invariant under changes of
the unit of measurement of \(y\), whereas \(\lambda\), and hence
\(\beta=\lambda^{2}/4\) when \(\alpha=1\), is not. Theorem
\ref{thm:johnson} also shows that the four quantities
\((\alpha,\beta,\mu,\sigma)\) determine only three parameters of the
distribution of \(y\); this is the subject of Section \ref{inference}.

\begin{remark}[Different rates]\label{rem:pqdist}
For $y=s(x)=\alpha\mathrm{e}^{px}-\beta\mathrm{e}^{-qx}$ with inverse $g$ the same arguments
give $F_{y}=\Phi\bigl((g-\mu)/\sigma\bigr)$, quantiles
$s(\mu+\sigma z_{u})$, density
$f_{y}(y)=\sigma^{-1}\varphi\bigl((g(y)-\mu)/\sigma\bigr)\big/
\bigl(p\alpha\mathrm{e}^{pg(y)}+q\beta\mathrm{e}^{-qg(y)}\bigr)$,
$\mathbb{P}(y\le0)=\Phi\bigl(((p+q)^{-1}\log(\beta/\alpha)-\mu)/\sigma\bigr)$ and
\[
\mathbb{E}\bigl(y^{k}\bigr)=\sum_{j=0}^{k}\binom{k}{j}\alpha^{j}(-\beta)^{k-j}
\exp\!\left\{r_{j}\mu+\tfrac12r_{j}^{2}\sigma^{2}\right\},\qquad
r_{j}=jp-(k-j)q .
\]
The right tail is of log-normal type with log-scale $p\sigma$ and the left
tail with log-scale $q\sigma$, so that the two tails may have different
weights. This family is not contained in Johnson's system.
\end{remark}

\section{Identification and likelihood inference}\label{inference}

\subsection{Model and likelihood}\label{model-and-likelihood}

Let \(y_{1},\dots,y_{n}\) be independent, and suppose that for some
\(\alpha,\beta>0\) the transformed observations
\(x_{i}=\sinh^{-1}_{(\alpha,\beta)}(y_{i})\) are normally distributed
with means \(\mu_{i}\) and common variance \(\sigma^{2}\). The means may
follow a linear model, \(\mu_{i}=w_{i}^{\top}\theta\), where the design
contains a constant; the case \(\mu_{i}=\mu\) is the leading example. As
in Box and Cox (1964), the likelihood is written on the original scale,
so that the Jacobian enters. From \eqref{eq:density}, up to an additive
constant, \begin{equation}
L(\alpha,\beta,\theta,\sigma^{2})
=-n\log\sigma-\frac{1}{2\sigma^{2}}\sum_{i=1}^{n}(x_{i}-\mu_{i})^{2}
-\frac12\sum_{i=1}^{n}\log\bigl(y_{i}^{2}+4\alpha\beta\bigr). \label{eq:loglik}
\end{equation}

\subsection{Identification}\label{identification}

\begin{theorem}[Identification]\label{thm:ident}
Let $P_{\alpha,\beta,\mu,\sigma}$ denote the distribution of
$\sinh_{(\alpha,\beta)}(x)$, $x\sim N(\mu,\sigma^{2})$. Then
\[
P_{\alpha,\beta,\mu,\sigma}=P_{\alpha',\beta',\mu',\sigma'}
\quad\Longleftrightarrow\quad
\alpha\mathrm{e}^{\mu}=\alpha'\mathrm{e}^{\mu'},\quad
\beta\mathrm{e}^{-\mu}=\beta'\mathrm{e}^{-\mu'},\quad
\sigma=\sigma' .
\]
Equivalently, the distribution determines, and is determined by,
\[
\bigl(\alpha\beta,\;\mu-\tfrac12\log(\beta/\alpha),\;\sigma\bigr)
=\bigl(\lambda^{2}/4,\;\mu-\tau,\;\sigma\bigr).
\]
In particular $\alpha$ and $\beta$ are not separately identified; the
parameter sets that give the same distribution as $(\alpha,\beta,\mu,\sigma)$
are exactly
$\{(\alpha\mathrm{e}^{t},\beta\mathrm{e}^{-t},\mu-t,\sigma):t\in\mathbb{R}\}$.
\end{theorem}

\begin{proof}
With $Z\sim N(0,1)$,
$\sinh_{(\alpha,\beta)}(\mu+\sigma Z)=A\,\mathrm{e}^{\sigma Z}-B\,\mathrm{e}^{-\sigma Z}=:h(Z)$, where
$A=\alpha\mathrm{e}^{\mu}$ and $B=\beta\mathrm{e}^{-\mu}$; this proves "$\Leftarrow$".
Conversely, let $\tilde h(z)=A'\mathrm{e}^{\sigma'z}-B'\mathrm{e}^{-\sigma'z}$ and suppose
$h(Z)$ and $\tilde h(Z)$ have the same distribution. Both functions are
continuous and strictly increasing, so their $u$-quantiles are $h(z_{u})$
and $\tilde h(z_{u})$, and equality for all $u\in(0,1)$ gives
$h=\tilde h$ on $\mathbb{R}$.
Since exponential functions with distinct rates are linearly independent,
and $\sigma,\sigma'>0$, the identity
$A\mathrm{e}^{\sigma z}-B\mathrm{e}^{-\sigma z}=A'\mathrm{e}^{\sigma'z}-B'\mathrm{e}^{-\sigma'z}$ for all $z$
forces $\sigma=\sigma'$, $A=A'$ and $B=B'$. The reformulation follows from
$AB=\alpha\beta$ and $A/B=\mathrm{e}^{2(\mu-\tau)}$, and the description of the
equivalence class from solving $\alpha'\mathrm{e}^{\mu'}=A$,
$\beta'\mathrm{e}^{-\mu'}=B$ with $t=\mu-\mu'$.
\end{proof}

The equivalence classes are the orbits of the translation identity in
Corollary \ref{cor:identities}: replacing \((\alpha,\beta)\) by
\((\alpha\mathrm{e}^{t},\beta\mathrm{e}^{-t})\) shifts the transformed
variable by \(-t\), which is absorbed by the location. The same holds
with \(\mu\) replaced by the intercept of a linear model for
\(\mu_{i}\), since the Jacobian term in \eqref{eq:loglik} depends on
\((\alpha,\beta)\) only through \(\alpha\beta\). If the location is
known, for instance \(\mu=0\), then \(\alpha\) and \(\beta\) are both
identified.

\begin{corollary}[Normalization]\label{cor:norm}
Each equivalence class contains exactly one element with $\alpha=1$, namely
$(1,\alpha\beta,\mu+\log\alpha,\sigma)$. The restriction $\alpha=1$ is
therefore a normalization without loss of generality, and under it
$(\beta,\mu,\sigma)\in(0,\infty)\times\mathbb{R}\times(0,\infty)$ is identified.
\end{corollary}

The normalization \(\alpha=1\) has two advantages over the convex
normalization \(\beta=1-\alpha\). First, \(\sinh^{-1}_{(1,\beta)}\) is
asymptotically equal to the logarithm with no additive constant, so that
\(\mu\) and \(\sigma\) are interpreted as in a log-normal model when
\(y\) is large. Second, \(\beta\in(0,\infty)\) covers all values of the
scale \(\lambda=2\sqrt\beta\), whereas \(\alpha(1-\alpha)\le\tfrac14\)
restricts the convex family to \(\lambda\le1\): the convex family is
\emph{not} a normalization but a genuine restriction, and one that
depends on the unit of measurement of \(y\).

From now on \(\alpha=1\), and we write \[
g_{\beta}(y)=\sinh^{-1}_{(1,\beta)}(y)
=\log\!\left(\frac{y+\sqrt{y^{2}+4\beta}}{2}\right),\qquad
x_{i}=x_{i}(\beta)=g_{\beta}(y_{i}).
\]

\subsection{Profile likelihood and score}\label{alpha1}

For a common mean \(\mu\) the log-likelihood is \begin{equation}
L(\beta,\mu,\sigma^{2})
=-n\log\sigma-\frac{1}{2\sigma^{2}}\sum_{i=1}^{n}(x_{i}-\mu)^{2}
-\frac12\sum_{i=1}^{n}\log\bigl(y_{i}^{2}+4\beta\bigr). \label{eq:loglik1}
\end{equation} For fixed \(\beta\) it is maximized by
\(\hat\mu_{\beta}=\bar x\) and
\(\hat\sigma^{2}_{\beta}=n^{-1}\sum_{i}(x_{i}-\bar x)^{2}\), which gives
the profile log-likelihood \begin{equation}
L_{p}(\beta)=-\frac n2\log\hat\sigma^{2}_{\beta}
-\frac12\sum_{i=1}^{n}\log\bigl(y_{i}^{2}+4\beta\bigr), \label{eq:profile}
\end{equation} a function of one variable. With a linear model for the
mean, \(\hat\sigma^{2}_{\beta}\) is the residual mean square from
regressing \(x(\beta)\) on the design, and everything below goes through
with \(x_{i}-\bar x\) replaced by the residuals.

\begin{proposition}[Score]\label{prop:score}
\begin{equation}
\frac{\mathrm{d}L_{p}}{\mathrm{d}\beta}
=-\,n\,\frac{\sum_{i}(x_{i}-\bar x)\big/\bigl(\mathrm{e}^{2x_{i}}+\beta\bigr)}
            {\sum_{i}(x_{i}-\bar x)^{2}}
-2\sum_{i}\frac{1}{\bigl(\mathrm{e}^{x_{i}}+\beta\mathrm{e}^{-x_{i}}\bigr)^{2}} .
\label{eq:score}
\end{equation}
\end{proposition}

\begin{proof}
Differentiating $y_{i}=\mathrm{e}^{x_{i}}-\beta\mathrm{e}^{-x_{i}}$ with respect to $\beta$
at fixed $y_{i}$ gives
$\partial x_{i}/\partial\beta=(\mathrm{e}^{2x_{i}}+\beta)^{-1}$. Moreover
$y_{i}^{2}+4\beta=(\mathrm{e}^{x_{i}}+\beta\mathrm{e}^{-x_{i}})^{2}$. Hence
$\mathrm{d}\hat\sigma^{2}_{\beta}/\mathrm{d}\beta
=2n^{-1}\sum_{i}(x_{i}-\bar x)/(\mathrm{e}^{2x_{i}}+\beta)$, because
$\sum_{i}(x_{i}-\bar x)=0$, and
$\tfrac{\mathrm{d}}{\mathrm{d}\beta}\tfrac12\log(y_{i}^{2}+4\beta)=2/(y_{i}^{2}+4\beta)$.
\end{proof}

The second term in \eqref{eq:score} is always negative: a larger
\(\beta\) compresses the transformed data, and the Jacobian penalizes
this. The first term is positive whenever \(x_{i}\) and
\((\mathrm{e}^{2x_{i}}+\beta)^{-1}\) are negatively correlated in the
sample, which is always the case since the latter is a decreasing
function of the former. The estimate \(\hat\beta\) balances the two.

Confidence intervals for \(\beta\) are conveniently obtained by
inverting the likelihood ratio test,
\(\{\beta:2[L_{p}(\hat\beta)-L_{p}(\beta)]\le\chi^{2}_{1,0.95}\}\). For
independent observations and an interior maximum the usual asymptotic
theory applies; for dependent data the interval is too narrow, see
Section \ref{dependent}.

\subsection{Equivariance}\label{equivariance}

\begin{proposition}[Equivariance]\label{prop:equiv}
Let $\hat\beta(y)$, $\hat\mu(y)$, $\hat\sigma(y)$ denote the maximum
likelihood estimates computed from $y=(y_{1},\dots,y_{n})$, assumed to exist
as an interior maximum of \eqref{eq:profile}.
\begin{enumerate}
\item \emph{Change of unit.} For $c>0$,
      $\hat\beta(cy)=c^{2}\hat\beta(y)$,
      $\hat\mu(cy)=\hat\mu(y)+\log c$ and
      $\hat\sigma(cy)=\hat\sigma(y)$.
\item \emph{Change of sign.}
      $\hat\beta(-y)=\hat\beta(y)$,
      $\hat\mu(-y)=\log\hat\beta(y)-\hat\mu(y)$ and
      $\hat\sigma(-y)=\hat\sigma(y)$.
\end{enumerate}
\end{proposition}

\begin{proof}
Write $L_{p}(\beta;y)$ for \eqref{eq:profile}. By the scaling identity,
$g_{c^{2}\beta}(cy_{i})=g_{\beta}(y_{i})+\log c$, so the transformed samples
differ by a constant and have the same variance, while
$\sum_{i}\log(c^{2}y_{i}^{2}+4c^{2}\beta)=2n\log c+\sum_{i}\log(y_{i}^{2}+4\beta)$.
Hence $L_{p}(c^{2}\beta;cy)=L_{p}(\beta;y)-n\log c$, which gives 1. By the
reflection identity, $g_{\beta}(-y_{i})=\log\beta-g_{\beta}(y_{i})$, so the transformed
samples again have the same variance, and the Jacobian term is even in
$y_{i}$; hence $L_{p}(\beta;-y)=L_{p}(\beta;y)$, which gives 2.
\end{proof}

Item 1 answers the objection that results based on the inverse
hyperbolic sine depend on the unit of measurement: when the scale is
estimated, a change of unit changes \(\hat\beta\) by the square of the
conversion factor and shifts the transformed variable by a constant, and
nothing else. It also means that \(\hat\beta\) is not comparable across
data sets with different levels; the scale-free quantities are
\(\hat\gamma=(\tfrac12\log\hat\beta-\hat\mu)/\hat\sigma\) and
\(\hat\delta=1/\hat\sigma\) of Theorem \ref{thm:johnson}, or
equivalently \(\hat\lambda\) relative to a location measure such as the
median.

\subsection{Limits of the profile
likelihood}\label{limits-of-the-profile-likelihood}

\begin{proposition}[Limits]\label{prop:limits}
Let $s_{y}^{2}=n^{-1}\sum_{i}(y_{i}-\bar y)^{2}>0$.
\begin{enumerate}
\item \emph{Linear limit.} As $\beta\to\infty$,
      $L_{p}(\beta)\to-\tfrac n2\log s_{y}^{2}$, the profile log-likelihood
      of the normal model for $y$ itself.
\item \emph{Logarithmic limit.} If all $y_{i}>0$, then as $\beta\to0$,
      $L_{p}(\beta)\to-\tfrac n2\log s_{\log y}^{2}-\sum_{i}\log y_{i}$, the
      profile log-likelihood of the log-normal model, where
      $s_{\log y}^{2}$ is the sample variance of $\log y_{i}$, assumed
      positive.
\item If no $y_{i}$ is zero and the sample contains both positive and
      negative values, then $L_{p}(\beta)\to-\infty$ as $\beta\to0$.
\item If at least one $y_{i}$ is exactly zero, then
      $L_{p}(\beta)\to+\infty$ as $\beta\to0$.
\end{enumerate}
(If all $y_{i}<0$, item 2 applies to $-y$ by Proposition \ref{prop:equiv}.)
\end{proposition}

\begin{proof}
1. By Proposition \ref{prop:interpolation},
$x_{i}=\tfrac12\log\beta+(y_{i}+r_{i})/(2\sqrt\beta)$ with
$|r_{i}|\le|y_{i}|^{3}/(24\beta)$, so
$4\beta\,\hat\sigma^{2}_{\beta}\to s_{y}^{2}$. Hence
$-\tfrac n2\log\hat\sigma^{2}_{\beta}=-\tfrac n2\log s_{y}^{2}
+\tfrac n2\log(4\beta)+o(1)$, while
$-\tfrac12\sum_{i}\log(y_{i}^{2}+4\beta)=-\tfrac n2\log(4\beta)+o(1)$.

2. By Proposition \ref{prop:interpolation}, $x_{i}\to\log y_{i}$, and
$\tfrac12\log(y_{i}^{2}+4\beta)\to\log y_{i}$.

3 and 4. As $\beta\to0$: $x_{i}\to\log y_{i}$ if $y_{i}>0$;
$x_{i}=\log\beta-\log|y_{i}|+o(1)$ if $y_{i}<0$, by Theorem
\ref{thm:inverse}; and $x_{i}=\tfrac12\log\beta$ if $y_{i}=0$. In case 3
the transformed sample splits into two groups whose distance is of order
$|\log\beta|$, so $\hat\sigma^{2}_{\beta}\to\infty$ and
$-\tfrac n2\log\hat\sigma^{2}_{\beta}\to-\infty$, while the Jacobian term
converges to $-\sum_{i}\log|y_{i}|$. In case 4, suppose $m\ge1$ of the
observations are zero. Then $\hat\sigma^{2}_{\beta}=O\bigl((\log\beta)^{2}\bigr)$,
so $-\tfrac n2\log\hat\sigma^{2}_{\beta}\ge-n\log|\log\beta|-C$ for some
constant $C$, whereas the Jacobian term contains
$-\tfrac m2\log(4\beta)=\tfrac m2|\log\beta|-m\log2$, which dominates.
\end{proof}

Items 1 and 2 show that the normal and the log-normal model are nested
in the family as boundary cases, so that the profile likelihood can be
used to compare them with the fitted transformation. Because the
hypotheses lie on the boundary of the parameter space, the likelihood
ratio statistic does not have its standard \(\chi^{2}_{1}\)
distribution, and such comparisons should be read as descriptive unless
the boundary is accounted for.

\begin{remark}[Exact zeros]\label{rem:zeros}
Item 4 is a genuine unboundedness of the likelihood, of the same kind as in
finite mixture models: as $\beta\to0$ the density \eqref{eq:density} at
$y=0$ is of order $\beta^{-1/2}$. The divergence is, however, extremely
slow. The proof shows that $L_{p}(\beta)$ starts to increase only when
$\tfrac m2|\log\beta|$ exceeds $n\log|\log\beta|$; with $n=1826$ and $m=16$,
as in the price series of Section \ref{illustration}, this requires
$|\log\beta|$ of the order of $2000$, that is, $\beta$ far below any
positive floating-point number. In practice the estimate is the
interior local maximum, found by maximizing over a range of $\beta$ that is
bounded away from zero. One should nevertheless be aware that exact zeros,
which do occur in price data because prices are quoted with finite
precision, make the global maximum likelihood estimator undefined.
\end{remark}

\begin{remark}[Different rates]\label{rem:pqinf}
For the family of Section \ref{general}, the argument in the proof of
Theorem \ref{thm:ident} shows that the distribution of
$\alpha\mathrm{e}^{px}-\beta\mathrm{e}^{-qx}$ determines, and is determined by,
$(\alpha\mathrm{e}^{p\mu},\,\beta\mathrm{e}^{-q\mu},\,p\sigma,\,q\sigma)$. Of the six
parameters $(\alpha,\beta,p,q,\mu,\sigma)$ four are identified, and
$\alpha=1$, $p=1$ is a normalization without loss of generality. The
resulting model, $y=\mathrm{e}^{x}-\beta\mathrm{e}^{-qx}$ with $x\sim N(\mu,\sigma^{2})$, has
parameters $(\beta,q,\mu,\sigma)$ and log-likelihood
\[
-n\log\sigma-\frac{1}{2\sigma^{2}}\sum_{i}(x_{i}-\mu)^{2}
-\sum_{i}\log\bigl(\mathrm{e}^{x_{i}}+q\beta\,\mathrm{e}^{-qx_{i}}\bigr),
\]
where $x_{i}$ solves $\mathrm{e}^{x_{i}}-\beta\mathrm{e}^{-qx_{i}}=y_{i}$. The base model
is the hypothesis $q=1$, an interior point, so that a likelihood ratio test
of $q=1$ is a specification test of the base model against asymmetric tail
behaviour.
\end{remark}

\section{Dependent data}\label{dependent}

For time series the natural model specifies the conditional distribution
of the transformed variable. Let \(x_{t}=g_{\beta}(y_{t})\) and consider
the AR(1) model \begin{equation}
x_{t}-\mu=\varphi\,(x_{t-1}-\mu)+\varepsilon_{t},\qquad
\varepsilon_{t}\sim\text{i.i.d. }N(0,\sigma^{2}),\qquad t=2,\dots,n. \label{eq:ar1}
\end{equation} For given \(\beta\) this is a standard least squares
problem. Put \begin{equation}
\mathrm{SSD}(\beta,\mu,\varphi)=\sum_{t=2}^{n}
\bigl[x_{t}-\mu-\varphi\,(x_{t-1}-\mu)\bigr]^{2}, \label{eq:ssd}
\end{equation} let \(\hat\mu(\beta)\), \(\hat\varphi(\beta)\) be the
least squares estimates for fixed \(\beta\), and let \begin{equation}
\mathrm{SSD}(\beta)=\min_{\mu,\varphi}\mathrm{SSD}(\beta,\mu,\varphi)
=\mathrm{SSD}\bigl(\beta,\hat\mu(\beta),\hat\varphi(\beta)\bigr) \label{eq:pssd}
\end{equation} be the profiled sum of squares, that is, the residual sum
of squares from regressing \(x_{t}\) on a constant and \(x_{t-1}\). It
is tempting to estimate \(\beta\) as well by minimizing \eqref{eq:ssd}
jointly over \((\beta,\mu,\varphi)\), that is, by minimizing
\eqref{eq:pssd} over \(\beta\). This does not work.

\begin{proposition}[Degeneracy of least squares]\label{prop:degenerate}
For a series $v=(v_{1},\dots,v_{n})$ let $R(v)$ denote the residual sum of
squares from the least squares regression of $v_{t}$ on a constant and
$v_{t-1}$, $t=2,\dots,n$, so that $\mathrm{SSD}(\beta)=R(x(\beta))$, and
assume that $y_{1},\dots,y_{n-1}$ are not all equal.
\begin{enumerate}
\item As $\beta\to\infty$, $4\beta\,\mathrm{SSD}(\beta)\to R(y)$. Hence, if
      $R(y)>0$, $\mathrm{SSD}(\beta)\to0$ at the rate $1/\beta$, and
      $\inf_{\beta>0}\mathrm{SSD}(\beta)=0$ is not attained.
\item Let $c_{t}=1,\tfrac12,0$ according as $y_{t}<0$, $y_{t}=0$,
      $y_{t}>0$, and assume that $c_{1},\dots,c_{n-1}$ are not all equal.
      Then $\mathrm{SSD}(\beta)/(\log\beta)^{2}\to R(c)$ as $\beta\to0$.
      Hence $\mathrm{SSD}(\beta)\to\infty$ unless the sign sequence $c_{t}$
      is an exact affine function of $c_{t-1}$.
\end{enumerate}
\end{proposition}

\begin{proof}
$R$ is invariant under adding a constant to the series, satisfies
$R(av)=a^{2}R(v)$, and is continuous at every $v$ for which
$v_{1},\dots,v_{n-1}$ are not all equal. For 1, Proposition
\ref{prop:interpolation} gives
$2\sqrt\beta\,(x_{t}-\tfrac12\log\beta)=y_{t}+r_{t}$ with
$|r_{t}|\le|y_{t}|^{3}/(24\beta)$, so
$4\beta\,R(x(\beta))=R(y+r)\to R(y)$. For 2, as in the proof of Proposition
\ref{prop:limits}, $x_{t}(\beta)=c_{t}\log\beta+O(1)$ as $\beta\to0$, so
$R(x(\beta))/(\log\beta)^{2}=R\bigl(x(\beta)/\log\beta\bigr)\to R(c)$.
\end{proof}

The profiled sum of squares \eqref{eq:pssd} is thus a decreasing curve
without an interior minimum: it measures the residuals in a unit that
itself shrinks with \(\beta\). This is the phenomenon familiar from the
Box--Cox analysis, where sums of squares for different values of the
transformation parameter are comparable only after normalization by the
Jacobian (Box and Cox 1964). The conditional Gaussian log-likelihood of
\(y_{2},\dots,y_{n}\) given \(y_{1}\) is \[
L_{c}(\beta,\mu,\varphi,\sigma^{2})
=-(n-1)\log\sigma-\frac{\mathrm{SSD}(\beta,\mu,\varphi)}{2\sigma^{2}}
-\frac12\sum_{t=2}^{n}\log\bigl(y_{t}^{2}+4\beta\bigr),
\] with profile \begin{equation}
L_{c,p}(\beta)=-\frac{n-1}{2}\log\frac{\mathrm{SSD}(\beta)}{n-1}
-\frac12\sum_{t=2}^{n}\log\bigl(y_{t}^{2}+4\beta\bigr). \label{eq:profilear}
\end{equation}

\begin{corollary}\label{cor:normssd}
Maximizing \eqref{eq:profilear} is equivalent to minimizing the
Jacobian-normalized sum of squares
\[
\mathrm{SSD}(\beta)\cdot\dot J(\beta)^{2},\qquad
\dot J(\beta)=\Bigl[\prod_{t=2}^{n}\sqrt{y_{t}^{2}+4\beta}\Bigr]^{1/(n-1)},
\]
where $\dot J(\beta)$ is the geometric mean of the reciprocal Jacobian
factors. This criterion converges to $\mathrm{SSD}_{y}$, the profiled sum
of squares of the untransformed series, as $\beta\to\infty$, and the first-order condition is
\[
\frac{n-1}{2\,\mathrm{SSD}(\beta)}\,
\frac{\partial\,\mathrm{SSD}}{\partial\beta}
+2\sum_{t=2}^{n}\frac{1}{y_{t}^{2}+4\beta}=0,
\]
with
\[
\frac{\partial\,\mathrm{SSD}}{\partial\beta}
=2\sum_{t=2}^{n}\bigl[x_{t}-\hat\mu-\hat\varphi(x_{t-1}-\hat\mu)\bigr]
\left(\frac{1}{\mathrm{e}^{2x_{t}}+\beta}-\frac{\hat\varphi}{\mathrm{e}^{2x_{t-1}}+\beta}\right).
\]
\end{corollary}

\begin{proof}
$-2L_{c,p}(\beta)/(n-1)=\log\mathrm{SSD}(\beta)+2\log\dot J(\beta)-\log(n-1)$.
The limit follows from Proposition \ref{prop:degenerate}, with
$\mathrm{SSD}_{y}=R(y)$, and $\dot J(\beta)^{2}/(4\beta)\to1$. The derivative of the profiled sum of
squares equals the partial derivative at $(\hat\mu,\hat\varphi)$ by the
envelope theorem, and $\partial x_{t}/\partial\beta=(\mathrm{e}^{2x_{t}}+\beta)^{-1}$
as in Proposition \ref{prop:score}.
\end{proof}

The extension to AR(\(p\)), or to a regression with lagged transformed
variables and exogenous regressors, is immediate: only the sum of
squares changes. Two further points should be noted. First, the estimate
of \(\beta\) from \eqref{eq:profile} and the one from
\eqref{eq:profilear} answer different questions: the former makes the
marginal distribution of the transformed series as close to Gaussian as
possible, the latter the innovations. They need not be close, see
Section \ref{illustration}. Second, confidence intervals based on
\eqref{eq:profile} treat the observations as independent and are too
narrow for autocorrelated data.

\section{Illustration: day-ahead electricity prices}\label{illustration}

We illustrate the results on German day-ahead electricity prices for the
hour at 11:00 UTC, January 1, 2021 to December 31, 2025, \(n=1{,}826\)
daily observations in EUR/MWh. The data are from the ENTSO-E
Transparency Platform (\url{https://www.entsoe.eu/}), a pan-European
platform on which data from the European electricity markets are freely
available. The price was zero or negative on 250 days (13.7 per cent),
rising from 15 days in 2021 to 109 days in 2025, and exactly zero on 16
days. Prices range from \(-266.92\) to \(676.88\) EUR/MWh. A
deterministic seasonal component, consisting of a day-of-week effect and
two annual harmonics estimated by least squares, is subtracted; the
deseasonalized series has 140 non-positive values (7.7 per cent).
Results for Danish prices were presented in H{\o}g (2026).

\begin{figure}[htbp]

{\centering \includegraphics[width=0.85\linewidth]{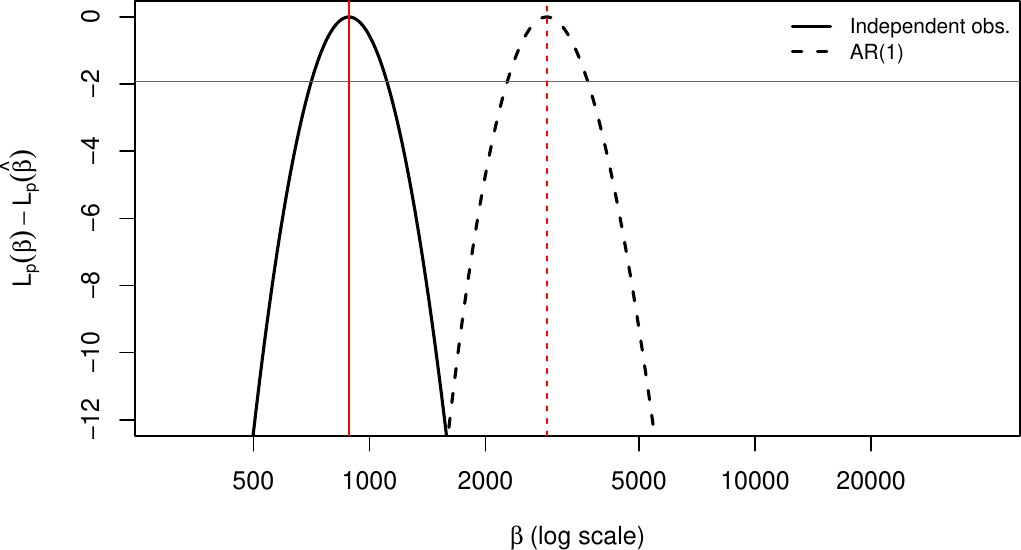} 

}

\caption{Profile log-likelihood for $\beta$ relative to its maximum. Solid: independent observations, \eqref{eq:profile}. Dashed: AR(1), \eqref{eq:profilear}. The horizontal line marks the limit of a 95 per cent likelihood ratio interval. \label{fig:profile}}\label{fig:fig-profile}
\end{figure}

\textbf{Estimates.} Maximizing \eqref{eq:profile} gives
\(\hat\beta=885.2\) with 95 per cent likelihood ratio interval
\([707,\,1{,}110]\), \(\hat\mu=4.40\) and \(\hat\sigma=0.69\). The
implied scale is \(\hat\lambda=2\sqrt{\hat\beta}=59.5\) EUR/MWh, and the
Johnson parameters of Theorem \ref{thm:johnson} are \(\hat\gamma=-1.46\)
and \(\hat\delta=1.46\). The profile log-likelihood (Figure
\ref{fig:profile}) has a single interior maximum. Since the
deseasonalized series contains no exact zeros, Remark \ref{rem:zeros}
does not apply to it; it would apply to the raw series.

\textbf{Fit on the original scale.} Equations \eqref{eq:mean} and
\eqref{eq:variance} give a model-based mean of 89.2 and standard
deviation of 87.1 EUR/MWh, against 89.3 and 88.0 in the data; the
model-based median \(\sinh_{(1,\hat\beta)}(\hat\mu)=70.5\) compares with
a sample median of 71.9; and by \eqref{eq:pneggamma} the model-based
probability of a non-positive value is \(\Phi(\hat\gamma)=7.1\) per
cent, against 7.7 per cent in the data.

\begin{figure}[htbp]

{\centering \includegraphics[width=0.85\linewidth]{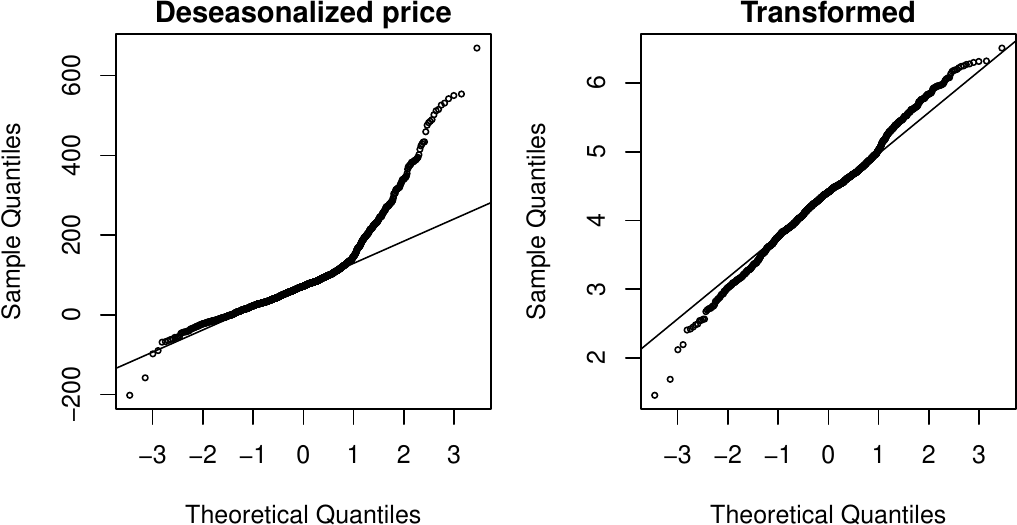} 

}

\caption{Normal QQ plots of the deseasonalized prices (left) and of the transformed prices $\sinh^{-1}_{(1,\hat\beta)}(y)$ (right). \label{fig:normality}}\label{fig:fig-normality}
\end{figure}

\textbf{Normality.} Table \ref{tab:moments} reports skewness and excess
kurtosis before and after transformation, and Figure \ref{fig:normality}
the corresponding normal QQ plots. The ordinary \(\sinh^{-1}\), which
corresponds to fixing \(\lambda=1\) EUR/MWh, is in effect logarithmic
for all observations and pulls the negative prices far into the left
tail; estimating the scale removes this.

\begin{table}[htbp]
\centering
\caption{Skewness and excess kurtosis of the deseasonalized prices before
and after transformation.}
\label{tab:moments}
\begin{tabular}{lrr}
\toprule
 & Skewness & Excess kurtosis \\
\midrule
Deseasonalized price $y$ & $1.89$ & $5.57$ \\
$\sinh^{-1}(y)$ (scale fixed at $\lambda=1$) & $-2.59$ & $6.16$ \\
$\sinh^{-1}_{(1,\hat\beta)}(y)$, $\hat\beta=885.2$ & $-0.02$ & $0.42$ \\
\bottomrule
\end{tabular}
\end{table}

\textbf{Dependent data.} The profiled sum of squares \eqref{eq:pssd} is
strictly decreasing in \(\beta\) on these data over the whole range
examined (\(10^{-6}\) to \(10^{12}\)), in line with Proposition
\ref{prop:degenerate}. The conditional likelihood \eqref{eq:profilear}
gives \(\hat\beta=2{,}885\) with interval \([2{,}278,\,3{,}681]\) and
\(\hat\varphi=0.78\), about three times the estimate under independence
(Figure \ref{fig:profile}). When part of the variation in the level is
slow and is absorbed by the autoregression, less skewness remains for
the transformation to remove, and a transformation closer to the linear
one suffices.

\textbf{Stability.} The estimate is not stable over subsamples. With the
seasonal model re-estimated on each subperiod, \eqref{eq:profile} gives
\(\hat\beta=2{,}090\) for 2021--2022 and \(\hat\beta=5{,}357\) for
2023--2025, both far above the full-sample value of 885; for the single
year 2023 the profile likelihood has no interior maximum, so that the
linear limit of Proposition \ref{prop:limits} cannot be rejected. The
reason is that the price level differs greatly between the crisis year
2022 and the following years: within a period of roughly constant level
a weaker transformation suffices than for the pooled sample, whereas
pooling periods with different levels produces additional right skewness
and hence a more logarithmic transformation. The estimated scale
therefore describes the sample at hand and should not be read as a
structural constant; and by Proposition \ref{prop:equiv} comparisons of
\(\hat\beta\) across markets are meaningful only after the difference in
price level has been taken into account.

\section{Concluding remarks}\label{concluding-remarks}

Letting the two weights in
\(\sinh(x)=\tfrac12\mathrm{e}^{x}-\tfrac12\mathrm{e}^{-x}\) be free
gives a family of bijections of the real line whose inverses behave like
the logarithm in both tails. The family is the orbit of \(\sinh\) under
translation and scaling, and this simple structure accounts for all of
its statistical properties: the translation part is not identified in a
model with a free location, which leaves the one-parameter family
\(\sinh^{-1}_{(1,\beta)}\); the scaling part makes \(\hat\beta\)
equivariant under changes of unit; and the two limits of the scale give
the log-normal and the normal model. On the original scale the model is
a Johnson \(S_U\) distribution with location zero, with explicit moments
and with \(\mathbb{P}(y\le0)=\Phi(\gamma)\).

Three practical lessons follow from the theory. The transformation
parameter must be estimated with the Jacobian included, since least
squares on the transformed scale is degenerate. Exact zeros make the
likelihood unbounded, although only at values of \(\beta\) that are
never reached numerically. And \(\hat\beta\) is not scale-free, so that
comparisons across data sets should be made in terms of \(\hat\gamma\)
and \(\hat\delta\), or of \(\hat\lambda\) relative to the level of the
series.

Several extensions are left for future work, among them inference at the
boundary of the parameter space, estimation in the family with different
rates, and models that combine the transformation with a location
parameter or a time-varying level.

\section*{Acknowledgements}\label{acknowledgements}
\addcontentsline{toc}{section}{Acknowledgements}

The author thanks participants in the Lunch Seminar Series at the
Department of Mathematical Sciences, Aalborg University (September
2025), and seminar participants at the Department of Economics,
Copenhagen Business School (April 2026), for their comments. The author
also thanks Kim Christensen for pointing him to the German price data
used in Section \ref{illustration}.

\section*{Declaration of generative AI and AI-assisted technologies in
the writing
process}\label{declaration-of-generative-ai-and-ai-assisted-technologies-in-the-writing-process}
\addcontentsline{toc}{section}{Declaration of generative AI and
AI-assisted technologies in the writing process}

During the preparation of this work, the author used Claude Fable 5.2 to
proofread and polish the language, draft parts of the text and R code,
run the numerical illustration, and assist with proof review and
editing. The author has verified all statements, code, and proofs and
takes full responsibility for the content of the paper. The underlying
ideas of the paper and the connection to Johnson's \(S_U\) distribution
are entirely the author's own work.

\section*{References}\label{references}
\addcontentsline{toc}{section}{References}

\protect\phantomsection\label{refs}


\begin{CSLReferences}{1}{1}
\bibitem[\citeproctext]{ref-barndorff1977}
Barndorff-Nielsen, O. 1977. {``Exponentially Decreasing Distributions
for the Logarithm of Particle Size.''} \emph{Proceedings of the Royal
Society of London. Series A} 353 (1674): 401--19.
\url{https://doi.org/10.1098/rspa.1977.0041}.

\bibitem[\citeproctext]{ref-bellemare2020}
Bellemare, M. F., and C. J. Wichman. 2020. {``Elasticities and the
Inverse Hyperbolic Sine Transformation.''} \emph{Oxford Bulletin of
Economics and Statistics} 82: 50--61.

\bibitem[\citeproctext]{ref-bickel1981}
Bickel, P. J., and K. A. Doksum. 1981. {``An Analysis of Transformations
Revisited.''} \emph{Journal of the American Statistical Association} 76
(374): 296--311.

\bibitem[\citeproctext]{ref-box1964}
Box, G. E. P., and D. R. Cox. 1964. {``An Analysis of
Transformations.''} \emph{Journal of the Royal Statistical Society.
Series B} 26 (2): 211--52.

\bibitem[\citeproctext]{ref-burbidge1988}
Burbidge, J. B., L. Magee, and A. L. Robb. 1988. {``Alternative
Transformations to Handle Extreme Values of the Dependent Variable.''}
\emph{Journal of the American Statistical Association} 83 (401):
123--27.

\bibitem[\citeproctext]{ref-duan1983}
Duan, N. 1983. {``Smearing Estimate: A Nonparametric Retransformation
Method.''} \emph{Journal of the American Statistical Association} 78
(383): 605--10.

\bibitem[\citeproctext]{ref-hoeg2026slides}
H{\o}g, E. 2026. \emph{Generalized Sine Hyperbolic Transformations: A
Flexible Framework for Financial Time Series with Non-Positive Values}.
Lecture slides. Talk at Department of Economics, Copenhagen Business
School, 20 April 2026.

\bibitem[\citeproctext]{ref-john1980}
John, J. A., and N. R. Draper. 1980. {``An Alternative Family of
Transformations.''} \emph{Journal of the Royal Statistical Society.
Series C (Applied Statistics)} 29 (2): 190--97.
\url{https://doi.org/10.2307/2986305}.

\bibitem[\citeproctext]{ref-johnson1949}
Johnson, N. L. 1949. {``Systems of Frequency Curves Generated by Methods
of Translation.''} \emph{Biometrika} 36 (1/2): 149--76.

\bibitem[\citeproctext]{ref-jones2009}
Jones, M. C., and A. Pewsey. 2009. {``Sinh-Arcsinh Distributions.''}
\emph{Biometrika} 96 (4): 761--80.
\url{https://doi.org/10.1093/biomet/asp053}.

\bibitem[\citeproctext]{ref-mullahy2024}
Mullahy, J., and E. C. Norton. 2024. {``Why Transform Y? The Pitfalls of
Transformed Regressions with a Mass at Zero.''} \emph{Oxford Bulletin of
Economics and Statistics} 86: 417--47.

\bibitem[\citeproctext]{ref-norton2022}
Norton, E. C. 2022. {``The Inverse Hyperbolic Sine Transformation and
Retransformed Marginal Effects.''} \emph{The Stata Journal} 22 (3):
702--12. \url{https://doi.org/10.1177/1536867X221124553}.

\bibitem[\citeproctext]{ref-schneider2011}
Schneider, S. 2011. {``Power Spot Price Models with Negative Prices.''}
\emph{The Journal of Energy Markets} 4 (4): 77--102.

\bibitem[\citeproctext]{ref-tsai2017}
Tsai, A. C., M. Liou, M. Simak, and P. E. Cheng. 2017. {``On Hyperbolic
Transformations to Normality.''} \emph{Computational Statistics \& Data
Analysis} 115: 250--66.
\url{https://doi.org/10.1016/j.csda.2017.06.001}.

\bibitem[\citeproctext]{ref-ungar1982}
Ungar, A. 1982. {``Generalized Hyperbolic Functions.''} \emph{The
American Mathematical Monthly} 89 (9): 688--91.

\bibitem[\citeproctext]{ref-yeo2000}
Yeo, I.-K., and R. A. Johnson. 2000. {``A New Family of Power
Transformations to Improve Normality or Symmetry.''} \emph{Biometrika}
87 (4): 954--59. \url{https://doi.org/10.1093/biomet/87.4.954}.

\end{CSLReferences}
\end{document}